\documentclass[12pt]{article}
\usepackage[english]{babel}
\usepackage{titling}
\usepackage{float}
\usepackage{indentfirst}

\usepackage[
letterpaper,
top=2cm,
bottom=2cm,
left=2.5cm,
right=2.5cm,
marginparwidth=1.75cm
]{geometry}

\usepackage{amsmath}
\usepackage{amssymb}
\usepackage{amsthm}
\usepackage{mathrsfs}

\usepackage{tabularx}
\usepackage{booktabs}
\usepackage{multirow}
\usepackage{longtable}
\usepackage{array}
\usepackage{colortbl}

\usepackage{graphicx}
\usepackage{rotating}
\usepackage{lscape}

\usepackage[
figurename=Fig.,
labelfont=bf,
labelsep=period
]{caption}
\usepackage{subcaption}

\usepackage{xcolor}

\usepackage[authoryear,round]{natbib}

\usepackage{algorithm}
\usepackage{algpseudocode}

\usepackage{listings}
\usepackage{courier}

\usepackage{hyphenat}
\usepackage{pdfpages}
\usepackage{fancyhdr}
\usepackage{lastpage}

\usepackage[
colorlinks=true,
linkcolor=blue,
citecolor=blue,
filecolor=magenta,
urlcolor=cyan
]{hyperref}

\hypersetup{
	unicode=false,
	pdftoolbar=true,
	pdfmenubar=true,
	pdffitwindow=false,
	pdfstartview={FitH},
	pdftitle={My title},
	pdfauthor={Author},
	pdfsubject={Subject},
	pdfcreator={Creator},
	pdfproducer={Producer},
	pdfkeywords={keywords},
	pdfnewwindow=true
}

\newtheorem{theorem}{Theorem}

\theoremstyle{definition}
\newtheorem{definition}[theorem]{Definition}
\newtheorem{remark}[theorem]{Remark}

\newtheorem{assumption}{\textit{Assumption}} 

\title{
\textbf{\fontsize{18pt}{22pt}\selectfont Directional Dependence in Metric Spaces: Measuring Strength and Quantifying Uncertainty} 
}
\author{
	Yangzhou Chen\textsuperscript{1}\thanks{Yangzhou Chen and Shuaida He contributed equally to this work.}
	\quad
	Shuaida He\textsuperscript{2}\footnotemark[1]
	\quad
	Xin Chen\textsuperscript{1}\thanks{Corresponding author. Email: \texttt{chenx8@sustech.edu.cn}.}
	\\[0.7em]
	\small \textsuperscript{1}Department of Statistics and Data Science, Southern University of Science and Technology
	\\[0.3em]
	\small \textsuperscript{2}School of Computing and Data Science, The University of Hong Kong
}
\date{}
\date{}

\begin{document}
\maketitle
\thispagestyle{fancy}

\begin{abstract}
	Symmetric dependence measures give the same value in both directions, even when one random object predicts the other more accurately. We develop inference for the Metric-Space Dependence Coefficient (MSDC), the ratio of explained to total variance in response ball indicators, with both variances averaged over balls. A nearest neighbor estimator based on pairwise distances is strongly consistent and yields a test of independence with analytic normal calibration. Under dependence, nearest neighbor bias can be comparable to the standard error. We correct the leading bias using cross-fitted estimates of differences in conditional ball probabilities between neighbors. We establish $\sqrt{n}$ asymptotic normality for the corrected estimator and construct confidence intervals without requiring coordinate derivatives. Simulations examine test power and interval coverage across spherical, matrix, and Wasserstein settings. In the Global CMT sample, geographically neighboring earthquakes tend to have similar focal-mechanism P axes. Conversely, events with the closest matches in P axis orientation have a median epicentral separation of $5{,}569$\,km.
\end{abstract}





\section{Introduction}
\label{sec:introduction}

Measuring the strength of dependence between two random variables is a foundational problem in statistics. Classical coefficients such as Pearson's correlation \citep{pearson1895note}, Spearman's rank correlation \citep{spearman1904proof}, and Kendall's tau \citep{kendall1938new} were built for scalar data, where linearity or monotonicity provides a natural notion of association. Two major features of modern data analysis challenge this classical framework. First, observations in many scientific fields are no longer Euclidean vectors. They are random objects in general metric spaces, such as probability distributions in urban mobility, epicentral locations on a sphere, or compressional axes in seismology \citep{marron2014overview,petersen2019frechet,dubey2019frechet}. Such spaces may lack a natural coordinate representation or linear structure, which limits the applicability of classical correlation measures. Reducing complex objects to scalar summaries often hides the main signal. Second, scientific questions are usually directional and quantitative. A researcher rarely stops at testing whether $X$ and $Y$ are independent. One wants to know how strongly $X$ determines $Y$, whether the reverse relation has the same strength, and how much uncertainty surrounds the estimate.

\begin{figure}[htbp]
	\centering
	\begin{subfigure}[t]{0.32\textwidth}
		\centering
		\includegraphics[width=\linewidth]{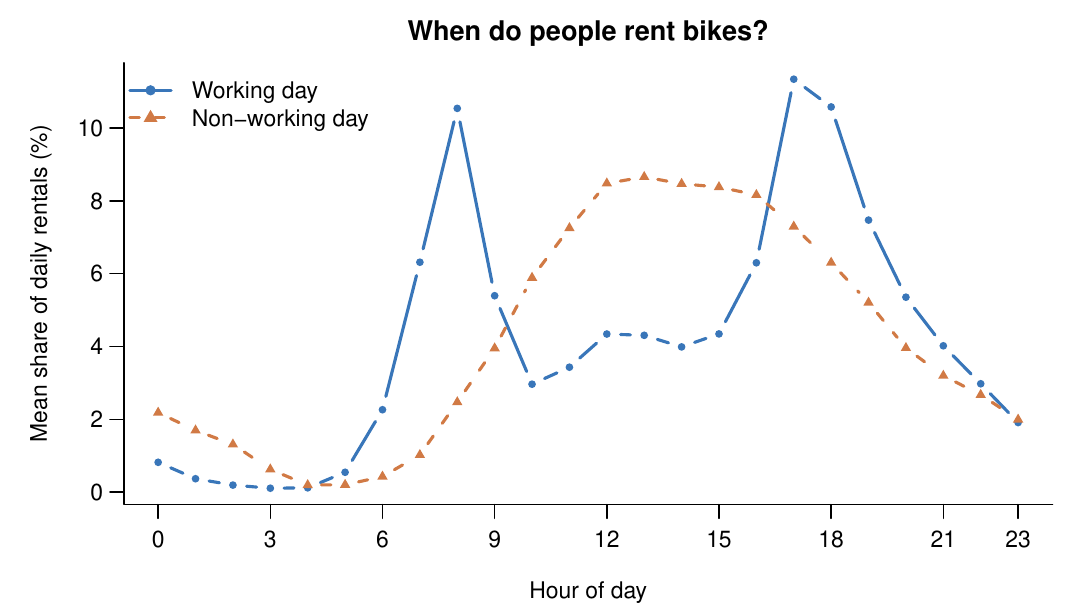}
		\caption{Hourly rental profiles}
		\label{fig:bike-profiles}
	\end{subfigure}\hfill
	\begin{subfigure}[t]{0.32\textwidth}
		\centering
		\includegraphics[width=\linewidth]{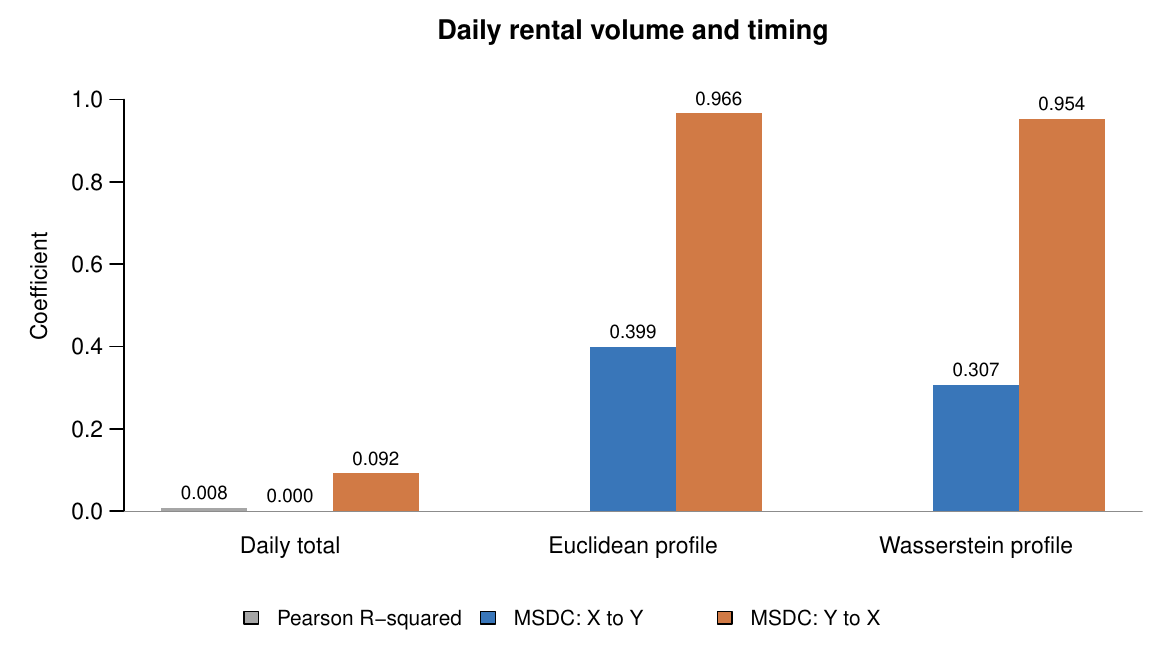}
		\caption{Volume versus timing}
		\label{fig:bike-rep}
	\end{subfigure}\hfill
	\begin{subfigure}[t]{0.32\textwidth}
		\centering
		\includegraphics[width=\linewidth]{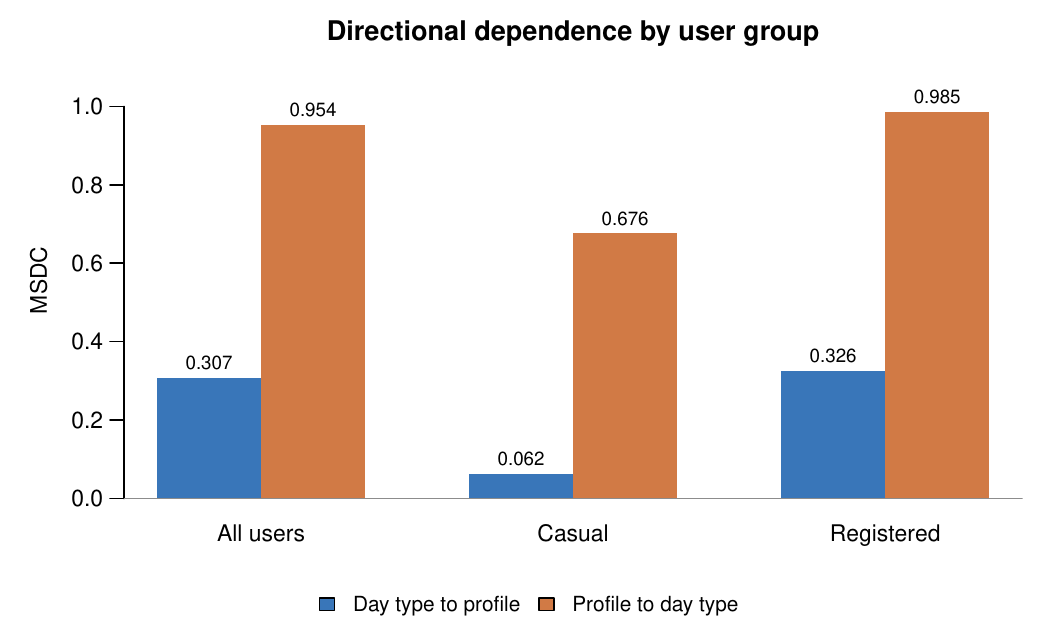}
		\caption{User group breakdown}
		\label{fig:bike-users}
	\end{subfigure}
	\caption{Capital Bikeshare data (655 days). (a) Mean hourly share of daily rentals on working and nonworking days. (b) Comparison of Pearson $r^2$ and directional MSDC across daily totals, Euclidean profiles, and quadratic Wasserstein profiles. (c) Directional Wasserstein MSDC by user group.}
	\label{fig:bike-all}
\end{figure}

The Capital Bikeshare data from Washington, D.C.\ \citep{fanaee2014event} illustrate this clearly. Across 655 complete daily records (443 working days and 212 nonworking days), the working day indicator $X$ shows almost no linear relation with the daily rental total. The mean count is 4,900 on working days and 4,558 on nonworking days, giving a Pearson correlation of only $r = 0.089$ ($r^2 = 0.008$). This weak summary hides opposing shifts across user groups. On working days, registered users rent 1,135 more bikes per day on average, while casual users rent 792 fewer, so the two changes largely cancel in the daily sum. Representing each day instead by its 24 hour rental distribution $Y$ reveals a clear contrast in the average hourly shares (Figure~\ref{fig:bike-profiles}). Working days peak at hour 8 (10.54\%) and hour 17 (11.34\%). Nonworking days have only 2.47\% of rentals at hour 8 and concentrate between hours 11 and 15 (41.23\% versus 20.42\%). Keeping the full distribution $Y$ preserves the signal, and it raises a basic statistical question: how should we measure directional dependence between two random objects $(X,Y)$ in general metric spaces, and how should we quantify the uncertainty of the estimate?

A large literature addresses dependence between random objects using symmetric measures of association. In Euclidean spaces, well known nonparametric methods include distance covariance \citep{szekely2007measuring,szekely2009brownian}, the Hilbert--Schmidt independence criterion \citep{gretton2005measuring,gretton2007kernel}, tests based on ranks and signs \citep{heller2013consistent,bergsma2014consistent}, and tests based on optimal transport \citep{shi2022distribution}. Several of these ideas extend directly to metric spaces. \citet{lyons2013distance} generalized distance covariance to metric spaces of strong negative type, and \citet{sejdinovic2013equivalence} connected it to kernel dependence measures. \citet{pan2020ball} proposed Ball covariance and Ball correlation by comparing joint and product probabilities over metric balls, building on the Ball divergence for comparing two distributions \citep{pan2018ball}. \citet{wang2024nonparametric} introduced the metric distribution function (MDF) and a metric association measure that equals squared Ball covariance for two random objects. \citet{zhou2026association} developed profile association and an independence test based on the distance profiles of random objects. These metric based methods can accommodate the full rental distribution $Y$. In the bike sharing data, testing $X \perp Y$ is even equivalent to testing whether the two day types share the same distribution of rental profiles. However, all of these measures are symmetric. Swapping $X$ and $Y$ does not change the population value. In practice, the two objects often play different roles. Fixing the same pair $(X,Y)$ in the bike sharing data and swapping their roles asks two separate questions: (i) knowing whether a day is a working day, how strongly does that determine the hourly rental profile? and (ii) seeing the full rental profile, how well does that identify the day type? A symmetric measure summarizes joint association, but it cannot reflect this choice of direction.

Directional measures capture this asymmetry. For scalar responses, work on regression dependence \citep{dette2013copula} led to rank and nearest neighbor estimators \citep{chatterjee2021new,azadkia2021simple}. Subsequent studies examined their power and detection thresholds \citep{shi2022power,lin2023boosting,auddy2024exact}. For random objects, the Fr\'echet correlation coefficient measures how much conditioning on the predictor reduces the Fr\'echet variance of the response \citep{he2026fr}. The unconditional form of kernel partial correlation measures distributional dependence through a chosen response kernel \citep{huang2022kernel}.

We study the \emph{Metric-Space Dependence Coefficient} (MSDC), $\xi(X,Y)$, which measures the fraction of integrated variance in response ball indicators explained by $X$. The choice of response determines where the balls are placed and hence the direction of the coefficient. This construction requires no choice of a response kernel. It is a special case of the sensitivity indices of \citet{gamboa2021sensitivity} and agrees with the Wasserstein ball index of \citet{fort2021global} for responses in $\mathcal P_2(\mathbb R)$. In the additive model $Y=f(X)+\varepsilon$ with independent noise of fixed law, the score depends on $f$ only through the distribution of $f(X)$, a fairness property discussed by \citet{chatterjee2021new}.

Applying MSDC to the bike sharing data under the quadratic Wasserstein metric illustrates both the value of full distributional representation and the meaning of directionality (Figure~\ref{fig:bike-rep}). From day type to daily total, MSDC is nearly zero ($0.0003$). With the full hourly distribution, the forward MSDC from day type to profile is $0.307$, while the reverse MSDC from profile to day type is $0.954$. Both numbers have direct meaning. Working days still vary from one day to the next, so knowing the day type leaves room for variation in the curve. Observing the full curve, however, almost determines the day type. In the sample, 643 of the 655 days share the same day type as their Wasserstein nearest neighbor. Splitting by user group sharpens the contrast (Figure~\ref{fig:bike-users}). Registered users show stronger dependence ($0.326$ forward and $0.985$ reverse) than casual users ($0.062$ and $0.676$). Using Euclidean distance on the 24 hourly shares gives the same qualitative pattern ($0.399$ and $0.966$).

Estimating directional strength is only part of the problem. Statistical analysis also requires quantifying the uncertainty of the estimate. For squared sample Ball covariance, \citet{pan2020ball} established a weighted chi-square limit under independence and a normal limit under fixed alternatives. For nearest neighbor directional coefficients, inference under general alternatives is much harder. Even for univariate Euclidean data, nonnull central limit theorems require specialized graph arguments \citep{lin2022limit}. In multivariate settings, nearest neighbor approximation can introduce a bias that is not negligible at the $n^{-1/2}$ scale. For scalar responses and Euclidean predictors, \citet{azadkia2026bias} estimate this bias using differences in conditional tail probabilities along nearest neighbor edges. For MSDC, the corresponding quantities are conditional probabilities of balls in the response space. Each ball is defined by two sample responses, and those same observations also enter the nearest neighbor statistic. Inference must therefore account for both the local approximation error and the use of empirical response anchors.

We develop a unified framework for estimating directional dependence and quantifying uncertainty in general metric spaces. First, under the directional limitability condition of \citet{wang2024nonparametric}, we show that $\xi(X,Y) \in [0,1]$, with $\xi(X,Y) = 0$ if and only if $X \perp Y$, and $\xi(X,Y) = 1$ if and only if $Y = f(X)$ almost surely. Second, under a bounded reverse nearest neighbor degree condition on a full measure subset of $\mathcal{X}$, we prove strong consistency of the sample coefficient $\widehat{\xi}_n$ and derive an analytically studentized normal limit under independence. This gives a fast test without permutations or tuning parameters. Third, to handle general alternatives without Euclidean coordinates, we lift the stochastic expansion to the intrinsic Hilbert space $\mathcal{H} = L^2(\mu \otimes \mu)$ under a local mass condition that allows unbounded predictors. Drawing on cross fitted debiased inference \citep{chernozhukov2018double}, we construct a debiased estimator $\widehat{\xi}_n^{\mathrm{bc}}$ that uses separate folds for regression estimation and empirical anchors. We establish $\sqrt{n}$ asymptotic normality of the corrected estimator and construct a consistent variance estimator for confidence intervals. We also establish sufficient conditions for kernel ridge regression to satisfy the regression requirements for asymptotically valid inference. Finally, we evaluate the proposed estimators in simulations and apply them to global earthquake mechanisms from the Global CMT catalog \citep{dziewonski1981determination,ekstrom2012global}, where epicenters on $\mathbb{S}^2$ and compressional P axes on $\mathbb{RP}^2$ display clear directional dependence.

The rest of the paper is organized as follows. Section~\ref{sec:methodology} introduces MSDC, establishes its population properties, and develops the nearest neighbor estimator and its bias correction. Section~\ref{sec:theory} establishes consistency and asymptotic normality and develops statistical inference under independence and general alternatives. Section~\ref{sec:simulation results} examines the finite sample performance in terms of size, power, bias, and confidence interval coverage. Section~\ref{sec:applications} analyzes the Global CMT earthquake data, and Section~\ref{sec:discussion} concludes with a discussion of limitations and extensions.

\section{Methodology}\label{sec:methodology}

For each ball in the response space, the indicator that $Y$ falls in the ball is a binary variable. Its variance has two parts. The variance of the conditional ball probability is the part explained by $X$, and the expected conditional variance is the part that remains. We use the first part to define MSDC and the second to construct its nearest neighbor estimator. This decomposition also identifies the term we correct for inference.

\subsection{Population MSDC}\label{subsec:pop-msdc}

Let $X$ and $Y$ take values in complete and separable metric spaces $(\mathcal X,d_{\mathcal X})$ and $(\mathcal M,d_{\mathcal M})$, equipped with their Borel $\sigma$-fields. Write $\mu=\mathcal L(Y)$ and let $\mu_x$ denote a regular conditional law of $Y$ given $X=x$. For $u,v\in\mathcal M$, let $C_{u,v}=\overline B_{\mathcal M}\{u,d_{\mathcal M}(u,v)\}$ be the closed ball centered at $u$ with radius $d_{\mathcal M}(u,v)$, and write $\delta_{u,v}(y)=I\{y\in C_{u,v}\}$. The metric distribution function (MDF) of a probability measure $\nu$ is $F_\nu^{\mathcal M}(u,v)=\nu(C_{u,v})$ \citep{wang2024nonparametric}. Thus $F_\mu^{\mathcal M}(u,v)$ is the marginal probability of the ball, and $g_{u,v}(x):=\mu_x(C_{u,v})$ is its conditional probability given $X=x$. We integrate the explained and total variances over balls by drawing the two anchors $u$ and $v$ independently from $\mu$.

\begin{definition}[Metric-Space Dependence Coefficient]\label{def:msdc}
	Let $D(Y):=\iint\operatorname{Var}\{\delta_{u,v}(Y)\}\,d\mu(u)d\mu(v)$ denote the integrated marginal variance of the ball indicators. When $D(Y)>0$, the Metric-Space Dependence Coefficient (MSDC) from $X$ to $Y$ is
	\begin{equation}\label{eq:msdc-pop}
		\xi(X,Y):=\frac{\iint\operatorname{Var}\{g_{u,v}(X)\}\,d\mu(u)d\mu(v)}{D(Y)}.
	\end{equation}
\end{definition}

By the law of total variance, the coefficient also satisfies
\[
\xi(X,Y)=1-\frac{\iint\mathbb E[\operatorname{Var}\{\delta_{u,v}(Y)\mid X\}]\,d\mu(u)d\mu(v)}{D(Y)}.
\]
Under independence, each conditional ball probability equals its marginal probability almost surely. If $Y$ is a measurable function of $X$, each ball indicator is determined by $X$. To establish the converse implications at both endpoints, we use the following geometric condition \citep{wang2024nonparametric}.

\begin{definition}[Directional limitedness]\label{def:directional-limited}
	Let $A\subseteq\mathcal M$, $\epsilon>0$, $0<\eta\le1/3$, and let $L$ be a positive integer. The metric $d_{\mathcal M}$ is directionally $(\epsilon,\eta,L)$-limited at $A$ if the following holds for every $a\in A$. Suppose $\mathcal D\subseteq A\cap\overline B_{\mathcal M}(a,\epsilon)$ has the following property. For every pair of distinct points $b,c\in\mathcal D$, we have $d_{\mathcal M}(x,c)\ge\eta d_{\mathcal M}(a,c)$ whenever $x\in\mathcal M$ satisfies $d_{\mathcal M}(a,x)=d_{\mathcal M}(a,c)$ and $d_{\mathcal M}(a,x)+d_{\mathcal M}(x,b)=d_{\mathcal M}(a,b)$. Then $|\mathcal D|\le L$.
\end{definition}

\begin{assumption}\label{assum:directional}
	For $P_X$-almost every $x$, at least one of the following conditions holds.
	\begin{enumerate}
		\item[(i)] For some $(\epsilon,\eta,L)$, the metric $d_{\mathcal M}$ is directionally $(\epsilon,\eta,L)$-limited at both $\operatorname{supp}(\mu)$ and $\operatorname{supp}(\mu_x)$.
		\item[(ii)] For every $\varepsilon>0$, there is a Borel set $A_{x,\varepsilon}\subseteq\mathcal M$ such that $\min\{\mu(A_{x,\varepsilon}),\mu_x(A_{x,\varepsilon})\}>1-\varepsilon$ and $d_{\mathcal M}$ is directionally limited at $A_{x,\varepsilon}$ for some $(\epsilon,\eta,L)$.
	\end{enumerate}
\end{assumption}

\begin{theorem}\label{thm:xi-characterization}
	Suppose that $Y$ is nondegenerate. Then $D(Y)>0$ and $0\le\xi(X,Y)\le1$. Independence implies $\xi(X,Y)=0$, and $Y=f(X)$ almost surely for some Borel measurable map $f:\mathcal X\to\mathcal M$ implies $\xi(X,Y)=1$. Under Assumption~\ref{assum:directional}, both converses hold.
\end{theorem}

The upper endpoint illustrates why the two directions can differ. For example, let $X$ be uniform on $[-1,1]$ and let $Y=X^2$. Then $\xi(X,Y)=1$. Given $Y$, the sign of $X$ remains undetermined, so $\xi(Y,X)<1$.

\subsection{Nearest neighbor estimation}\label{subsec:nn-msdc}

Let $(X_i,Y_i)_{i=1}^n$ be i.i.d.\ copies of $(X,Y)$, with $n\ge2$. For each $m$, let $N(m)$ index a nearest neighbor of $X_m$ among $\{X_\ell:\ell\ne m\}$.

\begin{remark}[Randomized tie breaking]\label{rem: N_m}
	Let $\{U_{m\ell}:m\ne\ell\}$ be i.i.d.\ $\operatorname{Unif}(0,1)$ random variables independent of the sample. Among the indices $\ell\ne m$ that minimize $d_{\mathcal X}(X_m,X_\ell)$, choose the one with the smallest $U_{m\ell}$. We retain the same priorities whenever the candidate set is restricted.
\end{remark}

Fix a ball $C_{u,v}$ and write $\delta_m=\delta_{u,v}(Y_m)$ and $g_m=g_{u,v}(X_m)$. The conditional variance of $\delta_m$ given $X_m$ is $g_m(1-g_m)$. To estimate its average, we use the response at the nearest neighbor of each predictor. Let $\mathcal G_n$ be the $\sigma$-field generated by $X_1,\ldots,X_n$ and the priorities in Remark~\ref{rem: N_m}. Given $\mathcal G_n$, the index $N(m)$ is fixed and distinct from $m$. Conditional independence of the responses gives $\mathbb E\{\delta_m(1-\delta_{N(m)})\mid\mathcal G_n\}=g_m(1-g_{N(m)})$. This approximates $g_m(1-g_m)$ when the conditional ball probabilities at the two predictors are close.

We average over observations and use all sample pairs $(Y_i,Y_j)$ as anchors. Write $\delta_{ijm}=\delta_{Y_i,Y_j}(Y_m)$ and define
\begin{equation}\label{eq:msdc-sample}
	\begin{aligned}
		\widehat D_n&:=\sum_{i,j=1}^n\left\{\sum_{m=1}^n\delta_{ijm}-\frac1n\left(\sum_{m=1}^n\delta_{ijm}\right)^2\right\},\quad
		\widehat N_n:=\sum_{i,j,m=1}^n\delta_{ijm}(1-\delta_{ij,N(m)}).
	\end{aligned}
\end{equation}
Write $D_n=\widehat D_n/n^3$ and $T_n=\widehat N_n/n^3$. These quantities estimate the integrated marginal variance and the integrated conditional variance, respectively. Their difference $S_n=D_n-T_n$ estimates the integrated explained variance. When $D_n>0$, the sample MSDC is
\begin{equation}\label{eq:msdc-hat}
	\widehat\xi_n:=\frac{S_n}{D_n}=1-\frac{\widehat N_n}{\widehat D_n}.
\end{equation}
Given the tie breaking priorities, it depends on the sample only through the two pairwise distance matrices and has no tuning parameters. For a scalar predictor, \citet{fort2021global} pair each observation with its successor in predictor rank and average products of ball indicators over empirical response anchors. Our estimator uses the same anchor average and pairs each observation with a nearest neighbor in the predictor space.

\begin{remark}[Fast computation]\label{rem:fast-comp}
	Direct computation of $\widehat\xi_n$ in \eqref{eq:msdc-hat} using the sums in \eqref{eq:msdc-sample} takes $O(n^3)$ operations. Given the pairwise distance matrices, this cost reduces to $O(n^2\log n)$. Write $\delta_{ij\cdot}=\sum_m\delta_{ijm}$ and $\delta_{i\cdot m}=\sum_j\delta_{ijm}$. For a fixed center $Y_i$, the balls are nested as their radii increase. Hence $\sum_j\delta_{ijm}\delta_{ij,N(m)}=\min\{\delta_{i\cdot m},\delta_{i\cdot N(m)}\}$, and
	\[
	\widehat D_n=\sum_{i,j=1}^n\left(\delta_{ij\cdot}-\frac{\delta_{ij\cdot}^2}{n}\right),\qquad \widehat N_n=\sum_{i,m=1}^n(\delta_{i\cdot m}-\delta_{i\cdot N(m)})_+,
	\]
	where $t_+=\max(t,0)$. Sorting the response distances from each center gives all counts in $O(n^2\log n)$ time, including ties. Finding all predictor neighbors takes $O(n^2)$ time. The resulting complexity has the same order as the general algorithm for sample Ball covariance \citep{pan2020ball}.
\end{remark}

\subsection{Bias correction and regression estimation}\label{subsec:bias-correction}

The nearest neighbor approximation can introduce a bias that matters for inference on $\xi(X,Y)$. For a fixed ball, the target residual variance is $g_m(1-g_m)$, while the conditional mean of its nearest neighbor estimate is $g_m(1-g_{N(m)})$. Subtracting the latter from the former gives $g_m\{g_{N(m)}-g_m\}$. Since $S_n=D_n-T_n$, this is the discrepancy to subtract from the estimated explained variance. Under independence it vanishes because $g_{u,v}(x)$ is constant in $x$ almost surely. Under dependence its average over observations and balls need not be negligible at the $n^{-1/2}$ scale.

To estimate this discrepancy, we use the observed ball indicator for the first factor and a regression fit for the difference in braces. For a fixed ball $C_{u,v}$, the predictor is $X_\ell$ and the regression response is the binary variable $\delta_{u,v}(Y_\ell)$. One choice is kernel ridge regression. Let $A$ be a training set of size $N$, let $k$ be a positive semidefinite kernel on $\mathcal X$, and choose $\lambda_N>0$. Write $\mathbf K_A=(k(X_i,X_j))_{i,j\in A}$, $\mathbf k_A(x)=(k(X_\ell,x))_{\ell\in A}$, and $\mathbf z_A(u,v)=(\delta_{u,v}(Y_\ell))_{\ell\in A}$, using the same index order throughout. The kernel ridge estimate of $g_{u,v}(x)$ is
\begin{equation}\label{eq:krr-ball-fit}
	\widehat g_{u,v}^{A}(x)=\mathbf k_A(x)^\top(\mathbf K_A+N\lambda_N I_N)^{-1}\mathbf z_A(u,v).
\end{equation}
For a given training set, every anchor pair uses the same kernel matrix. Only the response vector $\mathbf z_A(u,v)$ changes. We use the fitted values in \eqref{eq:krr-ball-fit} directly in the correction. Other regression estimators can be used under the conditions in Section~\ref{subsec:general-alt-theory}.

We use separate observations to train the regression and to supply the empirical anchors. Partition the sample indices into $K\ge2$ folds $I_1,\ldots,I_K$, independently of the data. Take $K$ fixed, with $|I_k|\ge2$ and $|I_k|\asymp n$. For $m\in I_k$, let $k(m)=k$ and write $\widehat g_{u,v}^{(-k)}$ for the fit trained on $I_k^c$. Take the anchors from $J_m=I_k\setminus\{m\}$, write $n_m=|J_m|$, and let $\widehat\mu_m=n_m^{-1}\sum_{\ell\in J_m}\delta_{Y_\ell}$ denote their empirical law. The neighbor $N(m)$ is still chosen from the full sample. Integrating over anchor pairs with respect to $\widehat\mu_m\otimes\widehat\mu_m$ gives the estimated correction
\begin{equation}\label{eq:bias-est}
	\widehat L_n:=\frac1n\sum_{m=1}^n\frac1{n_m^2}\sum_{i,j\in J_m}\delta_{ijm}\left\{\widehat g_{Y_i,Y_j}^{(-k(m))}(X_{N(m)})-\widehat g_{Y_i,Y_j}^{(-k(m))}(X_m)\right\}.
\end{equation}
The corrected numerator is $S_n^{\mathrm{bc}}=S_n-\widehat L_n$. Combining this with \eqref{eq:msdc-hat}, we obtain the bias corrected estimator
\begin{equation}\label{eq:msdc-bc}
	\widehat\xi_n^{\mathrm{bc}}:=\frac{S_n^{\mathrm{bc}}}{D_n}=\widehat\xi_n-\frac{\widehat L_n}{D_n}.
\end{equation}

\section{Asymptotic Theory and Inference}\label{sec:theory}

We study the large sample behavior of the estimators in \eqref{eq:msdc-hat} and \eqref{eq:msdc-bc}. Under independence, the raw estimator admits a studentized normal limit without regression adjustment. Under general alternatives, inference on the population coefficient requires control of the nearest neighbor approximation error. We establish conditions under which the bias correction achieves this and develop a feasible variance estimator for confidence intervals. All proofs are given in the Supplementary Material.

\subsection{Consistency and inference under independence}\label{subsec:null-theory}

The sample MSDC depends on the nearest neighbor graph of the predictors. To control the dependence among terms in \eqref{eq:msdc-sample}, we impose a bound on the reverse nearest neighbor degree at distinct predictor locations.

\begin{assumption}\label{assum:nn-degree}
	There exist a Borel set $\mathcal X_0\subseteq\mathcal X$ with $P_X(\mathcal X_0)=1$ and a constant $C_{\mathcal X}<\infty$ such that, for every finite collection of distinct points $x_1,\ldots,x_N\in\mathcal X_0$ with $N\ge2$ and every nearest neighbor selection $N_x(m)\in\arg\min_{\ell\ne m}d_{\mathcal X}(x_m,x_\ell)$, we have $
	\max_{1\le j\le N}\#\{m:N_x(m)=j\}\le C_{\mathcal X}.$
\end{assumption}

Assumption~\ref{assum:nn-degree} only concerns a full measure subset of the predictor space. It holds, for example, in finite dimensional Euclidean spaces and on spheres equipped with either geodesic or chordal distance. To describe the graph when predictor values coincide, let $d_m^-=\#\{r:N(r)=m\}$ denote the indegree of observation $m$ and let $\Delta_n=\max_m d_m^-$. Under the randomized tie breaking rule in Remark~\ref{rem: N_m}, we have $\Delta_n=O_p(\log n/\log\log n)$. The following theorem establishes strong consistency without requiring smoothness of the conditional distribution of $Y$ given $X$.

\begin{theorem}\label{thm:consistency-k1}
	Suppose that $D(Y)>0$ and Assumption~\ref{assum:nn-degree} holds. Then $\widehat\xi_n\xrightarrow{a.s.}\xi(X,Y)$.
\end{theorem}

We next consider testing $H_0:X\perp Y$. Under independence, the conditional ball probabilities are constant in $x$, so the nearest neighbor discrepancy identified in Section~\ref{subsec:bias-correction} vanishes. The raw estimator $\widehat\xi_n$ can therefore be used directly for inference under the null hypothesis.

The null variance depends on both the marginal distribution of $Y$ and the structure of the nearest neighbor graph. Let $M_n=\frac12\sum_{m=1}^n I\{N(N(m))=m\}$ denote the number of mutual nearest neighbor pairs. For $y,z\in\mathcal M$, define
\[
K_\mu(y,z):=\iint\delta_{u,v}(y)\delta_{u,v}(z)\,d\mu(u)d\mu(v).
\]
Let $K_1(y)=\int K_\mu(y,z)\,d\mu(z)$ and $K_0=\iint K_\mu(y,z)\,d\mu(y)d\mu(z)$. Write $\gamma(y)=K_1(y)-K_0$ and $\eta(y,z)=K_\mu(y,z)-K_1(y)-K_1(z)+K_0$. For independent copies $Y_1,Y_2$ of $Y$, put $\sigma_\gamma^2=\mathbb E\{\gamma(Y)^2\}$ and $\sigma_\eta^2=\mathbb E\{\eta(Y_1,Y_2)^2\}$. The null variance is
\begin{equation}\label{eq:null-variance}
	\tau_n^2=\frac{\sigma_\gamma^2}{n}\sum_{m=1}^n(d_m^--1)^2+\sigma_\eta^2\left(1+\frac{2M_n}{n}\right).
\end{equation}
The first term captures variation associated with the graph indegrees. The second captures variation along nearest neighbor edges, including the covariance between mutual nearest neighbor edges.

To estimate $\tau_n^2$, we replace $\mu$ by its empirical distribution. Let $\widehat K_{rs}=n^{-2}\sum_{i,j=1}^n\delta_{ijr}\delta_{ijs}$, $\widehat K_{r\cdot}=n^{-1}\sum_{s=1}^n\widehat K_{rs}$, and $\widehat K_{\cdot\cdot}=n^{-2}\sum_{r,s=1}^n\widehat K_{rs}$. The empirical counterparts of $\gamma$ and $\eta$ are
\[
\widehat\gamma_r=\widehat K_{r\cdot}-\widehat K_{\cdot\cdot},\qquad \widehat\eta_{rs}=\widehat K_{rs}-\widehat K_{r\cdot}-\widehat K_{s\cdot}+\widehat K_{\cdot\cdot}.
\]
Write $\widehat\sigma_\gamma^2=n^{-1}\sum_{r=1}^n\widehat\gamma_r^2$ and $\widehat\sigma_\eta^2=n^{-2}\sum_{r,s=1}^n\widehat\eta_{rs}^2$. The estimated null variance is
\begin{equation}\label{eq:null-variance-est}
	\widehat\tau_n^2=\frac{\widehat\sigma_\gamma^2}{n}\sum_{m=1}^n(d_m^--1)^2+\widehat\sigma_\eta^2\left(1+\frac{2M_n}{n}\right).
\end{equation}

\begin{theorem}\label{thm:null-asymptotic}
	Suppose that $X\perp Y$, $D(Y)>0$, and Assumption~\ref{assum:nn-degree} holds. Then $\sqrt n D_n\widehat\xi_n/\tau_n\Rightarrow N(0,1)$ and $\widehat\tau_n^2/\tau_n^2\xrightarrow{p}1$. Consequently,
	\[
	\frac{\sqrt n D_n\widehat\xi_n}{\widehat\tau_n}\Rightarrow N(0,1).
	\]
\end{theorem}

Theorem~\ref{thm:null-asymptotic} permits direct normal calibration of the independence test. Both the test statistic and its variance estimator are obtained from pairwise distances, with no regression fitting or permutation resampling.

\subsection{Inference under general alternatives}\label{subsec:general-alt-theory}

We now consider inference on the magnitude of $\xi(X,Y)$. The bias corrected estimator in \eqref{eq:msdc-bc} accounts for the discrepancy between the conditional ball probabilities at $X_m$ and $X_{N(m)}$. Its asymptotic behavior depends on how quickly the nearest neighbor distances shrink and how accurately the regression fit estimates changes in these probabilities.

Let $\mathcal H=L^2(\mu\otimes\mu)$, and regard the conditional MDF as an $\mathcal H$-valued function of the predictor by writing $g_x(u,v)=g_{u,v}(x)$. The following assumption controls the local probability mass of the predictor distribution and the regularity of $g_x$.

\begin{assumption}\label{assum:general-alt}
	There exist $r_0,d,\alpha,L>0$, $s>\max\{1/2,2\alpha/d\}$, and a measurable function $\kappa:\mathcal X\to(0,\infty)$ with $\mathbb E\{\kappa(X)^{-s}\}<\infty$ such that $P_X\{B_{\mathcal X}(x,r)\}\ge\kappa(x)r^d$ for $P_X$-almost every $x$ and all $0<r\le r_0$, where $B_{\mathcal X}(x,r)$ is the open ball of radius $r$ centered at $x$. Moreover, $\|g_x-g_{x'}\|_{\mathcal H}\le Ld_{\mathcal X}(x,x')^\alpha$ for $P_X^{\otimes2}$-almost every $(x,x')$ with $d_{\mathcal X}(x,x')\le r_0$.
\end{assumption}

The local mass condition allows the lower bound $\kappa(x)$ to vary across predictor locations. It therefore accommodates unbounded predictor distributions. For example, a nondegenerate Gaussian distribution in $\mathbb R^d$ satisfies the local mass bound with $\mathbb E\{\kappa(X)^{-s}\}<\infty$ for every $s\in(0,1)$. The required moment condition can thus be met when $2\alpha<d$.

The exponent $d$ controls the local probability mass on the predictor support. This is particularly relevant when the ambient space is infinite dimensional. For example, fix $P_0\in\mathcal P_2(\mathbb R^p)$ and let $P_\theta$ be its translate by $\theta\in\mathbb R^p$. If $\Theta$ is a random vector, then $X=P_\Theta$ is a random probability measure under the quadratic Wasserstein metric. Since $W_2(P_\theta,P_{\theta'})=\|\theta-\theta'\|$, the local mass of $X$ is governed by the distribution of the translation parameter $\Theta$.

We also require the regression estimator to approximate local differences in the conditional MDF. Write $\widehat g_x^{(-k)}(u,v)=\widehat g_{u,v}^{(-k)}(x)$ and $e_x^{(-k)}=\widehat g_x^{(-k)}-g_x$.

\begin{assumption}\label{assum:regression-adjustment}
	Let $s,d,r_0$ and $\mathcal X_0$ be as in Assumptions~\ref{assum:general-alt} and~\ref{assum:nn-degree}, and put $\ell_n=\log n/\log\log n$. There exist deterministic sequences $a_n>0$ and $U_n\ge1$ and a constant $\rho>0$ with $\rho/d<s$ such that $\max_{1\le k\le K}\sup_{x\in\mathcal X_0,\,u,v\in\operatorname{supp}(\mu)}|\widehat g_{u,v}^{(-k)}(x)|\le U_n$ almost surely, and
	\[
	\max_{1\le k\le K}\sup_{\substack{x,x'\in\mathcal X_0\\0<d_{\mathcal X}(x,x')\le r_0}}\frac{\|e_x^{(-k)}-e_{x'}^{(-k)}\|_{\mathcal H}}{d_{\mathcal X}(x,x')^\rho}=O_p(a_n),
	\]
	where $\sqrt n\,a_n n^{-\rho/d}\to0$, $U_n\ell_n/\sqrt n\to0$, and $U_n n^{1/2-s}\to0$.
\end{assumption}

Under Assumption~\ref{assum:general-alt}, the distance from a typical observation to its nearest neighbor is $O_p(n^{-1/d})$. The local increment condition in Assumption~\ref{assum:regression-adjustment} then controls the regression error along these edges at the rate $a_n n^{-\rho/d}$. The first rate requirement makes this error negligible at the $n^{-1/2}$ scale. These conditions involve only the predictor metric and the $\mathcal H$-norm of differences in the conditional MDF. They require no coordinate derivatives.

\begin{theorem}\label{thm:general-alt-clt}
	Suppose that $D(Y)>0$, Assumptions~\ref{assum:nn-degree}, \ref{assum:general-alt}, and~\ref{assum:regression-adjustment} hold, and $\liminf_{n\to\infty}v_n^2>0$. Then
	\[
	\frac{\sqrt n\,D(Y)\{\widehat\xi_n^{\mathrm{bc}}-\xi(X,Y)\}}{v_n}\Rightarrow N(0,1).
	\]
\end{theorem}

To construct confidence intervals, we estimate $v_n^2$ using the stochastic expansion underlying Theorem~\ref{thm:general-alt-clt}. The variance contains contributions from individual observations and nearest neighbor edges. The latter involve two observations that may belong to different folds. We therefore use regression fits trained outside one or two folds and require $K\ge3$.

\begin{assumption}\label{assum:variance-regression}
	Suppose $K\ge3$ and let $\mathfrak A_2=\{\mathcal A\subseteq\{1,\ldots,K\}:1\le|\mathcal A|\le2\}$. For each $\mathcal A\in\mathfrak A_2$, let $\check g^{(-\mathcal A)}$ be a $[0,1]$-valued estimator trained outside $\bigcup_{k\in\mathcal A}I_k$, satisfying $\max_{\mathcal A\in\mathfrak A_2}\int_{\mathcal X}\|\check g_x^{(-\mathcal A)}-g_x\|_{\mathcal H}^2\,dP_X(x)=o_p(\ell_n^{-3})$.
\end{assumption}

For kernel ridge regression, we use the fit in \eqref{eq:krr-ball-fit} with the corresponding training set and take $\check g_{u,v}^{(-\mathcal A)}(x)=\Pi_{[0,1]}\{\widehat g_{u,v}^{(-\mathcal A)}(x)\}$, where $\Pi_{[0,1]}(t)=\min\{1,\max\{0,t\}\}$. This projection is used in variance estimation, while the bias correction in \eqref{eq:bias-est} uses the original regression fit.

Let $\widehat a_m$ and $\widehat r_m$ be the estimated observation contributions, and let $\widehat c_{mr}$ be the estimated contribution associated with the pair $(m,r)$. The cross fitted variance estimator is
\begin{equation}\label{eq:general-alt-variance-est}
	\widehat v_n^2=\frac1n\sum_{m=1}^n\{\widehat a_m+(1+d_m^-)\widehat r_m\}^2+\frac1n\sum_{m=1}^n\{1+I(N(N(m))=m)\}\widehat c_{m,N(m)}^2.
\end{equation}
The indegree factor accounts for observations that appear as neighbors of several other observations. The indicator in the second term accounts for mutual nearest neighbor pairs. Under $H_0$, the population counterparts of $\widehat a_m$, $\widehat r_m$, and $\widehat c_{mr}$ reduce to $-2\gamma(Y_m)$, $\gamma(Y_m)$, and $\eta(Y_m,Y_r)$, respectively. Hence the conditional variance becomes
\[
\frac{\sigma_\gamma^2}{n}\sum_{m=1}^n\{-2+(1+d_m^-)\}^2
+\frac{\sigma_\eta^2}{n}\sum_{m=1}^n\{1+I(N(N(m))=m)\}
=\tau_n^2.
\]
Thus the conditional variance reduces to \eqref{eq:null-variance} under independence, and $v_n^2=\mathbb E(\tau_n^2)$.

\begin{theorem}\label{thm:general-alt-studentized}
	Suppose that the conditions of Theorem~\ref{thm:general-alt-clt} and Assumption~\ref{assum:variance-regression} hold. Then $\widehat v_n^2-v_n^2=o_p(1)$, and consequently
	\[
	\frac{\sqrt n\,D_n\{\widehat\xi_n^{\mathrm{bc}}-\xi(X,Y)\}}{\widehat v_n}\Rightarrow N(0,1).
	\]
\end{theorem}

Under the conditions of Theorem~\ref{thm:general-alt-studentized}, an asymptotic $100(1-\alpha)\%$ confidence interval for $\xi(X,Y)$ is
\begin{equation}\label{eq:msdc-ci}
	\widehat\xi_n^{\mathrm{bc}}\pm z_{1-\alpha/2}\frac{\widehat v_n}{\sqrt n\,D_n},
\end{equation}
where $z_{1-\alpha/2}$ is the $(1-\alpha/2)$th standard normal quantile. Corollary in the Supplementary Material gives sufficient conditions on the kernel, the conditional MDF, and the regularization parameter for kernel ridge regression to satisfy Assumptions~\ref{assum:regression-adjustment} and~\ref{assum:variance-regression}.

\section{Simulation Results}
\label{sec:simulation results}

We conduct five simulation studies to examine the finite sample performance of MSDC. Simulations I and II investigate the size and power of the independence test. Simulations III--V evaluate the accuracy of the dependence estimates, the effect of predictor dimension on bias correction, and the performance of confidence intervals under dependence.

\subsection{Independence testing}\label{subsec:simulation-null}

We compare the asymptotic (MSDC-A) and permutation (MSDC-P) versions of the MSDC test. Both use the same observed coefficient $\widehat\xi_n$ and nearest neighbor graph. MSDC-A uses the normal approximation in Theorem~\ref{thm:null-asymptotic}, while MSDC-P permutes the response labels with the graph held fixed. The competing methods are Ball covariance (BCov) \citep{pan2020ball}, distance covariance (dCov) \citep{szekely2007measuring}, the profile independence test (Profile) \citep{zhou2026association}, and the unconditional version of kernel partial correlation \citep{huang2022kernel}, implemented as KMAc in the \texttt{KPC} package.

We consider four models with different dependence structures, each indexed by $\beta\in[0,1]$, with $\beta=0$ corresponding to independence. All latent variables are generated independently unless otherwise specified.

\begin{enumerate}
	\item[\textbf{S1.}] \textit{Spherical winding.} Define $b(\theta,h)=(\sqrt{1-h^2}\cos\theta,\sqrt{1-h^2}\sin\theta,h)^\top$. Let $\Theta\sim\operatorname{Unif}(-\pi,\pi)$ and $H_X,H_Y\sim\operatorname{Unif}(-0.35,0.35)$. Set $X=b(\Theta,H_X)$ and $Y=b(3\Theta+\varepsilon,H_Y)$, where $\varepsilon$ follows a von Mises distribution with mean direction zero and concentration $2.5\beta$. Both objects lie on $\mathbb S^2$ and are equipped with geodesic distance. This model represents a nonlinear winding relationship between two spherical random objects.
	
	\item[\textbf{S2.}] \textit{Wasserstein shape.} Let $X\sim\operatorname{Unif}(0,1)$ and let $Y$ be a probability distribution with quantile function
	\[
	Q_Y(t)=t+\frac{a\sin(2\pi t)}{2\pi}+\frac{b\sin(4\pi t)}{4\pi},\qquad 0\le t\le1,
	\]
	where $a=0.6\tanh\{\beta\cos(4\pi X)+\varepsilon_1\}$, $b=0.2\varepsilon_2$, and $\varepsilon_1,\varepsilon_2\sim\operatorname{Unif}(-1,1)$. All response distributions have the same mean and median, both equal to $1/2$. Dependence arises through changes in distributional shape. We use the absolute distance for $X$ and the quadratic Wasserstein distance for $Y$.
	
	\item[\textbf{S3.}] \textit{SPD orientation with two branches.} Define
	\[
	A(t,h,r)=\exp\left\{\begin{pmatrix}h+r\cos t&r\sin t\\r\sin t&h-r\cos t\end{pmatrix}\right\}.
	\]
	Let $\Theta\sim\operatorname{Unif}(0,2\pi)$ and set $\Phi=3\Theta/2+\varepsilon/2+\pi C$, where $C\sim\operatorname{Bernoulli}(1/2)$ and $\varepsilon$ follows a von Mises distribution with mean direction zero and concentration $3\beta$. Generate $X=A(\Theta,H_X,R_X)$ and $Y=A(\Phi,H_Y,R_Y)$, with $H_X,H_Y\sim\operatorname{Unif}(-0.1,0.1)$ and $R_X,R_Y\sim\operatorname{Unif}(0.9,1.1)$. Given the predictor orientation, the response varies around two major-axis directions separated by $\pi/2$. Both matrices are equipped with log-Euclidean distance.
	
	\item[\textbf{S4.}] \textit{Discrete amplitude interaction.} Let $X=(U,V)$, where $U,V$ are independent and uniform on $\{0,1,2,3\}$. With probability $\beta$, set $G=(U+V)\bmod4$; otherwise draw $G$ independently and uniformly from $\{0,1,2,3\}$. Let $Y=R(1+0.7G)+0.22\varepsilon$, where $R$ takes values $\pm1$ with equal probability and $\varepsilon$ follows a standard Laplace distribution. We use Euclidean distances for both objects. Each predictor coordinate is marginally independent of $Y$, while the pair $(U,V)$ determines the distribution of the response amplitude when $\beta>0$. This model also produces frequent nearest neighbor ties.
\end{enumerate}

For each model, we consider $n\in\{100,200,400\}$ and a significance level of $0.05$. We generate 2,000 independent samples under the null and 500 samples for each alternative with $\beta\in\{0.25,0.50,0.75,1\}$. Each resampling procedure uses 199 replicates. All six tests are applied to the same sample.

\medskip
\noindent\textbf{Simulation I (Empirical size).} Table~\ref{tab:simulation-size} reports the rejection frequencies under independence. The permutation version of MSDC has empirical sizes between $4.25\%$ and $5.80\%$ across the 12 settings. The asymptotic version is conservative at $n=100$, with rejection frequencies ranging from $2.75\%$ to $3.60\%$. This is especially apparent in S4, where the asymptotic and permutation tests have empirical sizes of $2.75\%$ and $4.25\%$, respectively. Normal calibration improves as the sample size increases, although some conservatism remains in S4.

\begin{table}[tbp]
	\centering
	\caption{Empirical sizes (\%) of six independence tests at the nominal level $5\%$, based on 2,000 replications. MSDC-A and MSDC-P denote the asymptotic and permutation versions of MSDC, respectively.}
	\label{tab:simulation-size}
	\small
	\begin{tabular}{lrrrrrrr}
		\toprule
		Model & $n$ & MSDC-A & MSDC-P & BCov & dCov & Profile & KMAc\\
		\midrule
		S1 & 100 & 3.50 & 4.80 & 5.35 & 5.35 & 4.85 & 5.05\\
		& 200 & 4.35 & 5.15 & 5.20 & 4.80 & 4.70 & 5.80\\
		& 400 & 4.70 & 5.35 & 5.30 & 5.25 & 5.30 & 5.40\\
		\midrule
		S2 & 100 & 3.60 & 4.60 & 5.00 & 5.05 & 4.65 & 4.20\\
		& 200 & 3.90 & 4.80 & 5.15 & 4.80 & 4.70 & 4.95\\
		& 400 & 4.40 & 4.60 & 4.80 & 4.95 & 4.65 & 4.50\\
		\midrule
		S3 & 100 & 3.60 & 5.70 & 4.70 & 4.65 & 4.65 & 5.45\\
		& 200 & 4.35 & 5.60 & 4.45 & 4.60 & 4.20 & 5.30\\
		& 400 & 5.20 & 5.80 & 4.80 & 5.15 & 4.90 & 5.55\\
		\midrule
		S4 & 100 & 2.75 & 4.25 & 4.50 & 4.45 & 4.20 & 4.35\\
		& 200 & 4.30 & 4.95 & 5.05 & 4.90 & 5.00 & 6.05\\
		& 400 & 3.85 & 4.90 & 4.70 & 4.60 & 4.35 & 4.70\\
		\bottomrule
	\end{tabular}
\end{table}

\begin{figure}[tbp]
	\centering
	\includegraphics[width=0.76\textwidth]{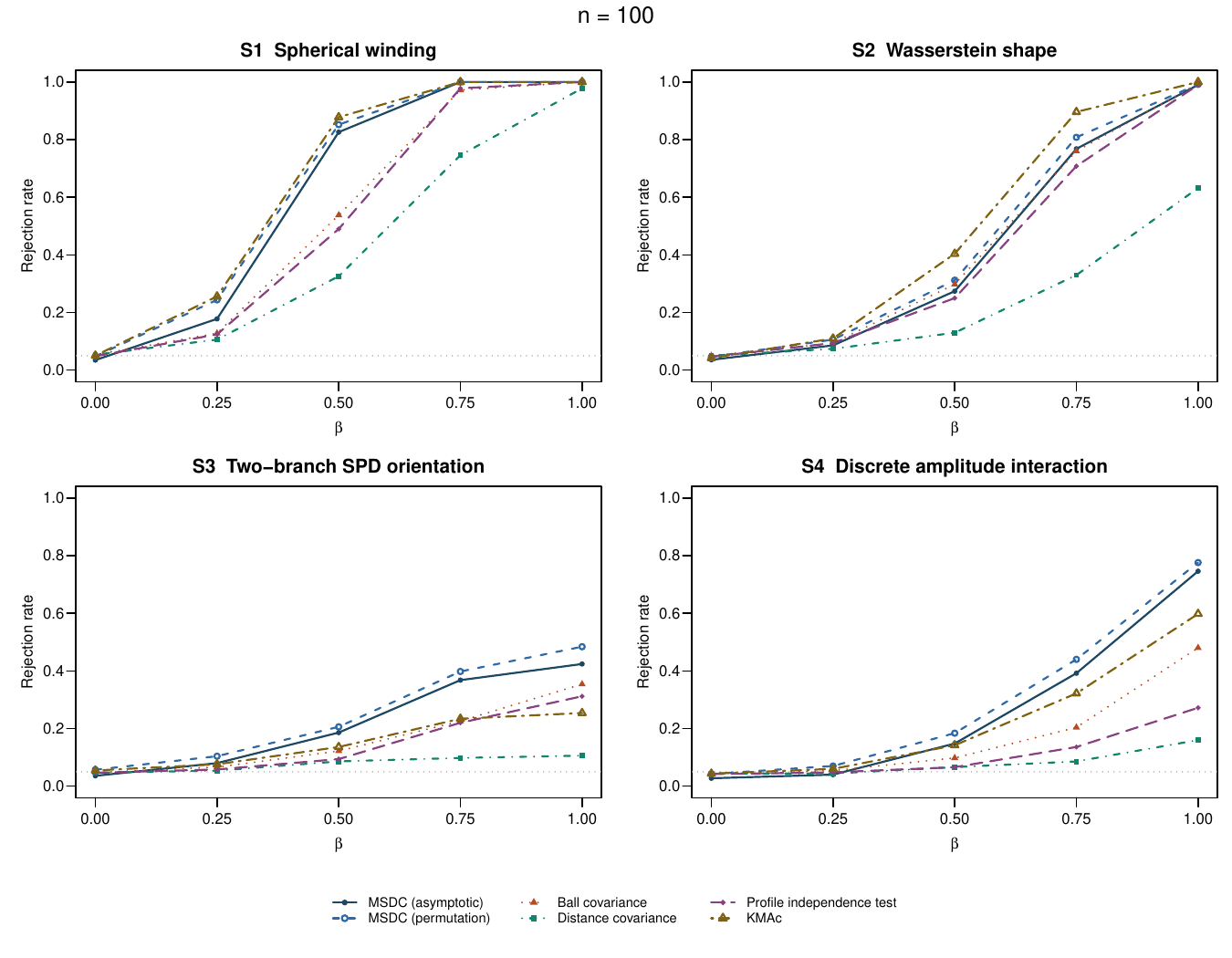}
	\caption{Empirical rejection frequencies of six independence tests for Models S1--S4 at $n=100$. The nominal significance level is $0.05$. Each alternative setting is based on 500 replications.}
	\label{fig:simulation-power}
\end{figure}

\medskip
\noindent\textbf{Simulation II (Empirical power).} Figure~\ref{fig:simulation-power} shows the rejection frequencies at $n=100$. Most methods have high power in S1 when dependence is strong. The differences are more pronounced in S3 and S4. In S3 at $\beta=1$, the asymptotic and permutation versions of MSDC attain powers of $0.424$ and $0.484$, compared with $0.354$ for Ball covariance and $0.312$ for the profile independence test. In S4, the corresponding MSDC powers are $0.746$ and $0.776$, while the highest power among the four competing methods is $0.598$ for KMAc. These results suggest that comparing responses at nearby predictor locations is effective for detecting dependence involving multiple orientation branches and interactions.

The power curves for $n=200$ and $400$ are given in Supplementary. The relative performance varies across models and sample sizes. For example, in S2 at $n=400$ and $\beta=0.5$, Ball covariance and the profile independence test attain power $1.000$, while the two MSDC tests attain $0.798$ and $0.814$. The permutation version of MSDC generally has higher power in smaller samples, consistent with the conservatism of normal calibration. Results for an additional binary scale model are also reported in the Supplementary Material.

\medskip
\noindent\textbf{Computation times.} Table~\ref{tab:simulation-timing} reports median computation times over 30 replications under independence using a single computational worker. Timings exclude data generation and computation of the input distance matrices. The asymptotic MSDC test is second fastest in all settings, following distance covariance. Analytical calibration also substantially reduces the computation time compared with permutation MSDC.

\begin{table}[tbp]
	\centering
	\caption{Median computation times (seconds) of six independence tests under independence.}
	\label{tab:simulation-timing}
	\small
	\begin{tabular}{lrrrrrrr}
		\toprule
		Model & $n$ & MSDC-A & MSDC-P & BCov & dCov & Profile & KMAc\\
		\midrule
		S1 & 100 & 0.007 & 0.020 & 0.113 & 0.003 & 1.492 & 0.943\\
		& 200 & 0.023 & 0.075 & 0.511 & 0.012 & 3.659 & 1.884\\
		& 400 & 0.117 & 0.326 & 2.252 & 0.052 & 11.441 & 3.787\\
		\midrule
		S2 & 100 & 0.007 & 0.019 & 0.113 & 0.003 & 1.481 & 0.928\\
		& 200 & 0.023 & 0.067 & 0.509 & 0.012 & 3.667 & 1.843\\
		& 400 & 0.115 & 0.290 & 2.250 & 0.049 & 11.334 & 3.706\\
		\midrule
		S3 & 100 & 0.007 & 0.020 & 0.115 & 0.003 & 1.489 & 0.958\\
		& 200 & 0.023 & 0.074 & 0.512 & 0.012 & 3.678 & 1.892\\
		& 400 & 0.115 & 0.323 & 2.250 & 0.049 & 11.451 & 3.795\\
		\midrule
		S4 & 100 & 0.007 & 0.018 & 0.105 & 0.003 & 1.357 & 1.801\\
		& 200 & 0.024 & 0.061 & 0.447 & 0.012 & 3.724 & 3.421\\
		& 400 & 0.117 & 0.264 & 1.883 & 0.049 & 13.656 & 6.825\\
		\bottomrule
	\end{tabular}
\end{table}

\subsection{Estimation and inference under dependence}\label{subsec:simulation-alternative}

We next examine the original estimator $\widehat\xi_n$ in \eqref{eq:msdc-hat} and the bias corrected estimator $\widehat\xi_n^{\mathrm{bc}}$ in \eqref{eq:msdc-bc}. We use two data generating mechanisms for which the population coefficient can be evaluated numerically. The two mechanisms produce dependence through changes in mixture weights and conditional location, respectively.

\medskip
\noindent\textbf{Mixture model.} Let $U$ be uniform on $\mathbb S^d$ and define $q_L(t)=\int_0^t(1-s^2)^L\,ds/\int_0^1(1-s^2)^L\,ds$. Conditional on $U=u$, generate an angle $\Phi$ from
\[
\mathcal L(\Phi\mid U=u)=w(u)P_++\{1-w(u)\}P_-,\qquad w(u)=\frac{1+\eta q_L(u_1)}{2},
\]
where $P_+$ and $P_-$ have densities proportional to $(1+\cos\phi)^J$ and $(1-\cos\phi)^J$ on $[0,2\pi)$, respectively. The parameter $\eta$ controls the variation in mixture weights, while $L$ and $J$ determine the shapes of the weight function and the component distributions.

We represent the latent predictor $U$ in three metric spaces. For spherical predictors, take $X=U$. For SPD predictors, embed $U$ in the orthonormal coordinates of a symmetric matrix and apply the matrix exponential. For Wasserstein predictors, construct a distribution with 64 equally weighted atoms given by
\[
Q_U(t_\ell)=t_\ell+c_d\sqrt{2}\sum_{j=1}^{d+1}U_j\sin(2\pi jt_\ell),
\]
where $t_\ell=(\ell-1/2)/64$ and $c_d=\{4\pi\sqrt{2\sum_{j=1}^{d+1}j^2}\}^{-1}$. Under the corresponding metrics, these representations preserve the nearest neighbor ordering of the latent predictor.

For spherical responses, we set $Y=(\cos\Phi,\sin\Phi,0)^\top$. For SPD responses, we set $Y=A(\Phi,0,0.45)$, where $A$ is defined in Model S3. For Wasserstein responses, we take $Y=N\{0.6\cos\Phi,(1.5+0.6\sin\Phi)^2\}$ as a Gaussian probability distribution. We use geodesic, log-Euclidean, and quadratic Wasserstein distances, respectively. In all three representations, ball membership corresponds to membership in a circular arc. The population MSDC is evaluated by deterministic numerical integration.

\medskip
\noindent\textbf{Wrapped normal model.} Let $\Theta,Z\sim\operatorname{Unif}(0,2\pi)$ and set $X=(0.8\cos\Theta,0.8\sin\Theta,0.6\cos Z,0.6\sin Z)^\top$. Let $Y=(\cos\Phi,\sin\Phi,0)^\top$, where $\Phi=(\Theta+\varepsilon)\bmod2\pi$ and $\varepsilon\sim N(0,\sigma_\varepsilon^2)$ is independent of $X$. The predictor lies on a two dimensional torus embedded in $\mathbb S^3$, and the response lies on the equator of $\mathbb S^2$. Both objects are equipped with spherical geodesic distance. Fourier expansion gives
\[
\xi(X,Y)=\frac{6}{\pi^2}\sum_{k=1}^{\infty}\frac{\exp(-k^2\sigma_\varepsilon^2)}{k^2}.
\]
We take $\sigma_\varepsilon=1.3$, giving $\xi(X,Y)\approx0.11235$.

Throughout Simulations III--V, we consider $n\in\{200,500,1000,2000\}$ with 500 independent replications for each setting. We use three balanced random folds and Gaussian kernels in the predictor coordinates for KRR. The bandwidth is one for spherical and SPD predictors and $c_d$ for Wasserstein predictors. The regularization parameter is $\lambda_N=0.1N^{-1/3}$, where $N$ is the training sample size. The bias correction uses the original KRR fit. For variance estimation, the regression includes an unpenalized intercept, and the fitted conditional probabilities are projected onto $[0,1]$.

\medskip
\noindent\textbf{Simulation III (Point estimation).} We consider three mixture settings, M1, M2, and M3, corresponding to sphere to sphere, SPD to Wasserstein, and Wasserstein to SPD dependence, with parameters $(d,\eta,L,J)=(2,0.8,0,2)$, $(3,0.8,1,3)$, and $(2,0.9,1,4)$, respectively. The fourth setting, WN, is the wrapped normal model. Table~\ref{tab:simulation-estimation} reports the results for $n=200$ and $2000$, with the complete results given in Supplementary. 

Bias correction reduces the absolute empirical bias in all eight settings reported in the table and reduces RMSE in six of them. For M2 at $n=2000$, the bias decreases in magnitude from $0.00076$ to $0.00010$. Across the four models, the corrected RMSE decreases from approximately $0.044$--$0.046$ at $n=200$ to $0.014$--$0.015$ at $n=2000$. The main effect of bias correction in these settings is to improve centering. We next examine how the nearest neighbor bias and the benefit of its correction vary with predictor dimension.

\begin{table}[tbp]
	\centering
	\caption{Empirical bias and RMSE of the original and bias corrected MSDC estimators in Simulation III. Both bias and RMSE are multiplied by $10^3$.}
	\label{tab:simulation-estimation}
	\small
	\begin{tabular}{lrrrrrr}
		\toprule
		& & & \multicolumn{2}{c}{Bias} & \multicolumn{2}{c}{RMSE}\\
		\cmidrule(lr){4-5}\cmidrule(lr){6-7}
		Model & $\xi(X,Y)$ & $n$ & Raw & Corrected & Raw & Corrected\\
		\midrule
		M1 & 0.06084 & 200  & -1.890 & -1.763 & 44.245 & 44.331\\
		&         & 2000 & -1.001 & -0.940 & 14.082 & 14.076\\
		\midrule
		M2 & 0.09232 & 200  & -8.198 & -6.923 & 44.733 & 44.592\\
		&         & 2000 & -0.762 & -0.100 & 15.111 & 15.080\\
		\midrule
		M3 & 0.16308 & 200  & -7.230 & -6.239 & 46.505 & 46.092\\
		&         & 2000 & -0.430 & -0.275 & 14.404 & 14.356\\
		\midrule
		WN & 0.11235 & 200  & -6.972 & -6.470 & 45.853 & 45.654\\
		&         & 2000 & -1.222 & -1.116 & 13.576 & 13.579\\
		\bottomrule
	\end{tabular}
\end{table}

\medskip
\noindent\textbf{Simulation IV (Effect of predictor dimension).} We use the mixture model with spherical predictors and Wasserstein responses, fix $(\eta,L,J)=(0.9,1,4)$, and vary the predictor dimension over $d\in\{2,3,4\}$. Table~\ref{tab:simulation-dimension} reports the empirical bias of both estimators.

\begin{table}[tbp]
	\centering
	\caption{Empirical bias ($\times 10^3$) of the raw and bias corrected MSDC estimators at different predictor dimensions.}
	\label{tab:simulation-dimension}
	\small
	\setlength{\tabcolsep}{4pt}
	\begin{tabular}{rrrrrrrrrr}
		\toprule
		& & \multicolumn{2}{c}{$n=200$}
		& \multicolumn{2}{c}{$n=500$}
		& \multicolumn{2}{c}{$n=1000$}
		& \multicolumn{2}{c}{$n=2000$}\\
		\cmidrule(lr){3-4}\cmidrule(lr){5-6}
		\cmidrule(lr){7-8}\cmidrule(lr){9-10}
		$d$ & $\xi(X,Y)$ & Raw & Corrected & Raw & Corrected & Raw & Corrected & Raw & Corrected\\
		\midrule
		2 & 0.16308 & -6.853 & -5.607 & -5.544 & -5.027 & -0.623 & -0.320 & -0.776 & -0.630\\
		3 & 0.13247 & -7.052 & -4.412 & -3.783 & -1.834 & -2.951 & -1.570 & -2.510 & -1.543\\
		4 & 0.11192 & -13.845 & -9.881 & -5.424 & -1.853 & -4.454 & -1.594 & -4.509 & -2.235\\
		\bottomrule
	\end{tabular}
\end{table}

Bias correction reduces the absolute empirical bias in all 12 settings. At each sample size, the reduction in absolute bias increases with predictor dimension. For example, at $d=4$ and $n=500$, the absolute bias decreases by approximately $66\%$, from $0.00542$ to $0.00185$. The improvement in centering is particularly relevant for confidence interval construction, which we examine in Simulation V.

\medskip
\noindent\textbf{Simulation V (Confidence intervals).} We examine the finite sample performance of the confidence interval in \eqref{eq:msdc-ci}. We retain the three metric space combinations M1--M3 from Simulation III, now with dimensions $d=2,3,4$, respectively, and common mixture parameters $(\eta,L,J)=(0.8,1,3)$. We also include the wrapped normal model. The corresponding population coefficients are $0.11365$, $0.09232$, $0.07800$, and $0.11235$.

To assess the effect of variance estimation, we compare two studentized statistics,
\[
Z_{\mathrm{KK}}=\frac{\sqrt n D_n\{\widehat\xi_n^{\mathrm{bc}}-\xi(X,Y)\}}{\widehat v_n},\qquad Z_{\mathrm{KO}}=\frac{\sqrt n D_n\{\widehat\xi_n^{\mathrm{bc}}-\xi(X,Y)\}}{\widehat v_{n,\mathrm{or}}},
\]
where $\widehat v_n^2$ is the feasible variance estimator in \eqref{eq:general-alt-variance-est} and $\widehat v_{n,\mathrm{or}}^2$ is the oracle variance estimator computed from the known population contributions on the observed nearest neighbor graph. Both statistics use the same bias corrected point estimate. Thus their comparison helps assess the accuracy of the feasible variance estimator.

\begin{table}[tbp]
	\centering
	\caption{Empirical coverage probabilities (\%) and average lengths of nominal $95\%$ confidence intervals based on the feasible variance estimator in Simulation V. Each setting uses 500 replications.}
	\label{tab:simulation-coverage}
	\small
	\setlength{\tabcolsep}{4pt}
	\begin{tabular}{lrrrrrrrrr}
		\toprule
		& & \multicolumn{4}{c}{Coverage probability} & \multicolumn{4}{c}{Interval length}\\
		\cmidrule(lr){3-6}\cmidrule(lr){7-10}
		Model & $\xi(X,Y)$ & 200 & 500 & 1000 & 2000 & 200 & 500 & 1000 & 2000\\
		\midrule
		M1 & 0.11365 & 97.2 & 97.2 & 95.8 & 93.0 & 0.206 & 0.119 & 0.081 & 0.056\\
		M2 & 0.09232 & 97.8 & 96.0 & 95.2 & 94.8 & 0.208 & 0.118 & 0.081 & 0.056\\
		M3 & 0.07800 & 98.4 & 95.0 & 95.0 & 94.8 & 0.208 & 0.118 & 0.081 & 0.056\\
		WN & 0.11235 & 97.6 & 96.4 & 94.8 & 96.8 & 0.200 & 0.113 & 0.077 & 0.054\\
		\bottomrule
	\end{tabular}
\end{table}

Table~\ref{tab:simulation-coverage} shows that the feasible intervals are conservative at $n=200$, with empirical coverage between $97.2\%$ and $98.4\%$. At $n=200$, the mean feasible variance is between 1.35 and 1.43 times the mean oracle variance. At $n=1000$, the coverage probabilities range from $94.8\%$ to $95.8\%$. By $n=2000$, the ratios of the mean feasible and oracle variances range from $0.996$ to $1.013$. The feasible coverage probabilities are $93.0\%$, $94.8\%$, $94.8\%$, and $96.8\%$ for the four settings, compared with $92.6\%$, $95.2\%$, $95.2\%$, and $96.8\%$ when using the oracle variance. The Monte Carlo standard error near the nominal coverage is approximately one percentage point. Meanwhile, the average length of the feasible interval decreases from $0.200$--$0.208$ at $n=200$ to $0.054$--$0.056$ at $n=2000$.

\begin{figure}[tbp]
	\centering
	\includegraphics[width=0.85\textwidth]{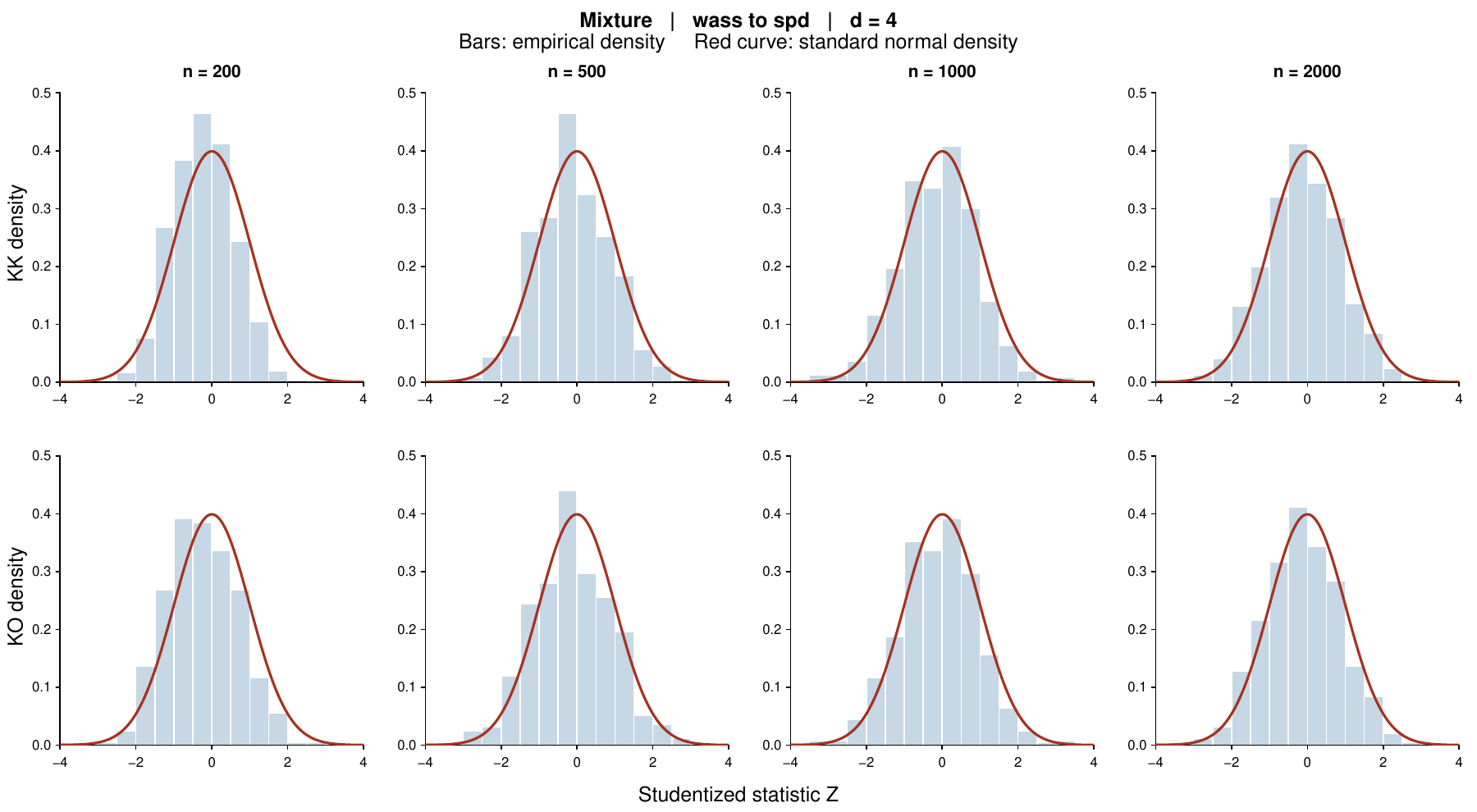}
	\caption{Empirical distributions of the studentized statistics for M3 in Simulation V. The upper and lower rows correspond to the feasible and oracle variance estimators, respectively. The red curves represent the standard normal density.}
	\label{fig:simulation-z}
\end{figure}

Figure~\ref{fig:simulation-z} shows the empirical distributions of $Z_{\mathrm{KK}}$ and $Z_{\mathrm{KO}}$ for M3. At $n=200$, the distribution of $Z_{\mathrm{KK}}$ is more concentrated, reflecting the upward bias in the feasible variance estimator. As the sample size increases, the two distributions become closer and exhibit approximately normal shapes. Results for the remaining models and detailed variance diagnostics are given in the Supplementary Material.

The simulations support the use of MSDC for both independence testing and inference on the strength of dependence. Permutation calibration improves size control in small samples, while the asymptotic test is computationally more efficient. Under dependence, bias correction improves the centering of the estimator, particularly in higher dimensional settings. The proposed variance estimator yields confidence intervals with coverage close to the nominal level in the larger samples considered.

\section{Real Data Analysis}\label{sec:applications}

We apply MSDC to global earthquake source mechanisms from the Global Centroid Moment Tensor (Global CMT) catalog \citep{dziewonski1981determination,ekstrom2012global}. In global seismology, epicentral locations trace tectonic plate boundaries, while focal mechanisms reflect the local style of crustal and lithospheric deformation. This setting naturally raises two distinct directional questions: (i) globally, do geographically nearby earthquakes tend to exhibit more similar compressional stress orientations? and (ii) conversely, when two earthquakes share very similar compressional orientations, how far apart are their epicenters typically located? Swapping the roles of predictor and response changes the response object, the distance unit, and the scientific question, making bidirectional MSDC well suited for summarizing both aspects of the relationship.

\begin{figure}[tbp]
	\centering
	\includegraphics[width=0.95\textwidth]{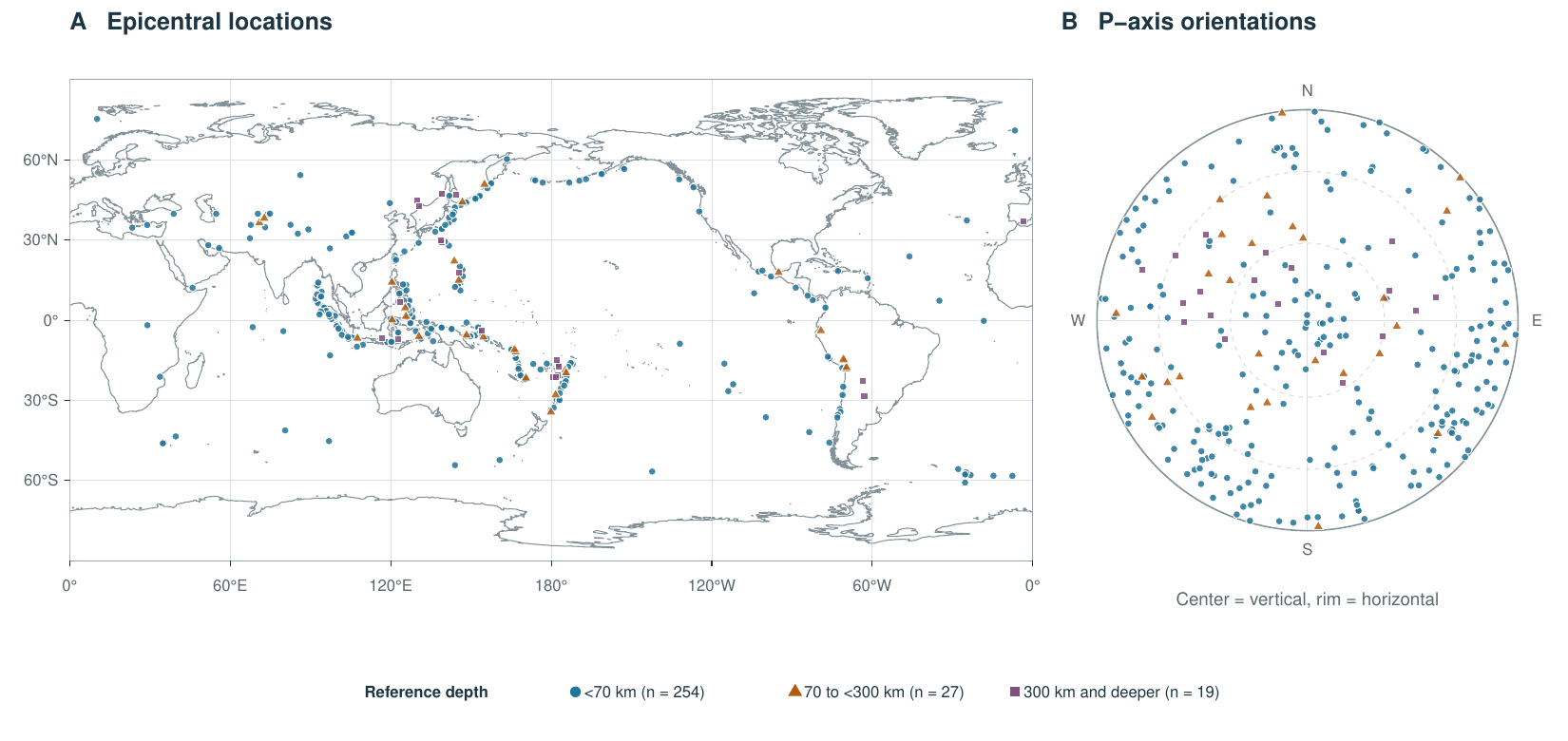}
	\caption{Global CMT primary sample ($n=300$ earthquakes with $m_b \ge 5.5$, 2000--2013). (A) Epicentral locations on $\mathbb S^2$. (B) Lower-hemisphere equal-area projection of focal-mechanism P-axis orientations on $\mathbb{RP}^2$, represented in each event's local North--East--Down coordinate frame (center corresponds to vertical and rim to horizontal). Symbols indicate reference focal depth: $<70$\,km ($n=254$), $70$ to $<300$\,km ($n=27$), and $\ge 300$\,km ($n=19$).}
	\label{fig:cmt-objects}
\end{figure}

The observation unit is a single earthquake. Starting from the $70{,}044$ events in the full Global CMT catalog, we retain events from the year $2000$ onward with body-wave magnitude $m_b \ge 5.5$ recorded in the first catalog header line, yielding $4{,}484$ eligible earthquakes spanning January 1, 2000 to September 24, 2013. Our primary analysis is based on a random sample of $n=300$ events from this eligible set. Each earthquake is represented by two non-Euclidean objects: its epicentral location $X \in \mathbb S^2$, equipped with great-circle distance, and its focal-mechanism P axis $Y \in \mathbb{RP}^2$, represented as an undirected unit axis in the event's local North--East--Down coordinate frame and equipped with the projective angular distance $d_{\mathbb{RP}^2}(v_i,v_j)=\arccos(|v_i^\top v_j|)$. Orientations are therefore compared relative to each event's local coordinate frame rather than a single global Cartesian frame. Figure~\ref{fig:cmt-objects} displays the epicentral locations and lower-hemisphere equal-area projections of the focal-mechanism P axes for the primary sample, stratified by focal depth ($<70$\,km, $70$ to $<300$\,km, and $\ge 300$\,km).

Table~\ref{tab:cmt-primary} summarizes the bidirectional MSDC estimates, tests, and nominal $95\%$ confidence intervals for the primary sample (Panel~A), using the same three-fold Gaussian KRR implementation as in Section~\ref{sec:simulation results}, alongside the four competing independence tests from Section~\ref{subsec:simulation-null} (Panel~B). Both directions of MSDC provide strong evidence against independence under analytical and permutation calibration. From epicentral location to focal-mechanism P axis, the bias-corrected MSDC is $0.2721$ with a nominal $95\%$ confidence interval of $[0.1927, 0.3514]$. In the reverse direction, from P axis to location, the bias-corrected MSDC is $0.2134$ with a nominal $95\%$ confidence interval of $[0.1211, 0.3057]$. The bias corrected estimates are close to their raw counterparts in both directions. All competing tests likewise attain the minimum attainable $p$-value of $0.001$ with 999 resamples. Beyond detecting dependence, MSDC quantifies its strength in each direction. The estimates suggest that epicentral location explains approximately $27.2\%$ of the integrated variation in P axis ball indicators, while P axis orientation explains $21.3\%$ of the corresponding variation in epicentral location.

\begin{table}[tbp]
	\centering
	\caption{Global CMT primary sample ($n=300$). Panel~A reports bidirectional MSDC estimates, analytical $p$-values (Theorem~\ref{thm:null-asymptotic}), permutation $p$-values ($999$ replicates), standard errors, and nominal $95\%$ confidence intervals under the i.i.d.\ reference theory. Panel~B reports competing tests ($999$ resamples; half-sample calibration for Profile).}
	\label{tab:cmt-primary}
	\small
	\setlength{\tabcolsep}{5pt}
	\resizebox{\linewidth}{!}{%
		\begin{tabular}{lccccccc}
			\toprule
			\multicolumn{8}{l}{\textit{Panel A: Bidirectional MSDC}}\\
			Direction & $\widehat\xi_n$ & $\widehat\xi_n^{\mathrm{bc}}$ & SE & Nominal 95\% CI & $Z$ & $p_{\mathrm{asymp}}$ & $p_{\mathrm{perm}}$ \\
			\midrule
			Location $\to$ P axis & 0.2728 & 0.2721 & 0.0405 & $[0.1927,0.3514]$ & 12.27 & $6.88\times10^{-35}$ & 0.001 \\
			P axis $\to$ Location & 0.2145 & 0.2134 & 0.0471 & $[0.1211,0.3057]$ & 5.61 & $1.01\times10^{-8}$ & 0.001 \\
			\midrule
			\multicolumn{8}{l}{\textit{Panel B: Competing methods}}\\
			Method & Statistic & \multicolumn{5}{l}{Notes / auxiliary measure} & $p$-value \\
			\midrule
			BCov & 0.0186 & \multicolumn{5}{l}{Unweighted Ball covariance (symmetric)} & 0.001 \\
			dCov & 0.1215 & \multicolumn{5}{l}{Distance correlation $\mathrm{dCor}=0.2556$ (symmetric)} & 0.001 \\
			Profile & 2.1174 & \multicolumn{5}{l}{Profile independence test (symmetric)} & 0.001 \\
			KMAc (Location $\to$ P axis) & 0.3514 & \multicolumn{5}{l}{Directional, $1$-NN with Gaussian response kernel} & 0.001 \\
			KMAc (P axis $\to$ Location) & 0.1961 & \multicolumn{5}{l}{Directional, $1$-NN with Gaussian response kernel} & 0.001 \\
			\bottomrule
		\end{tabular}%
	}
\end{table}

\begin{figure}[tbp]
	\centering
	\includegraphics[width=0.95\textwidth]{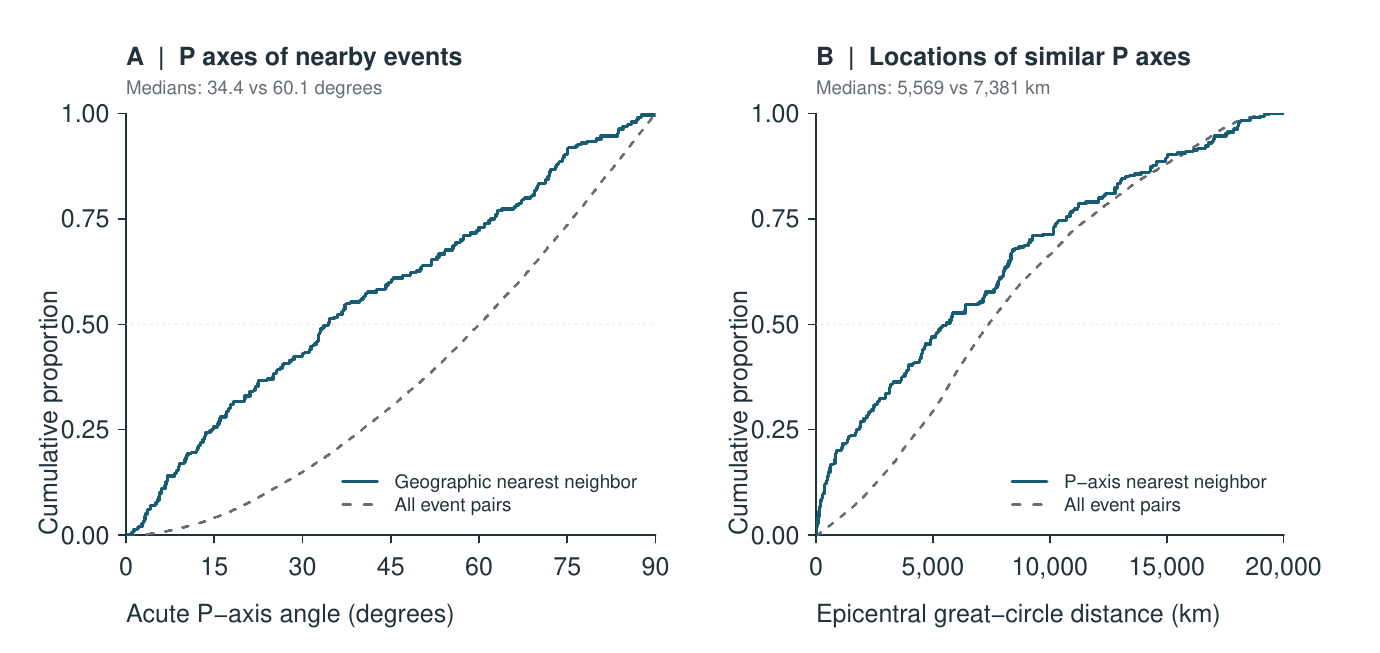}
	\caption{Physical nearest-neighbor summaries for the Global CMT primary sample ($n=300$). (A) Empirical cumulative distribution function of acute P-axis angles between each event and its geographic nearest neighbor (solid curve; median $34.4^\circ$) versus all $44{,}850$ unordered event pairs (dashed curve; median $60.1^\circ$). (B) Empirical cumulative distribution function of epicentral great-circle distances between each event and its P-axis nearest neighbor (solid curve; median $5{,}569$\,km) versus all unordered event pairs (dashed curve; median $7{,}381$\,km).}
	\label{fig:cmt-physical}
\end{figure}

Figure~\ref{fig:cmt-physical} illustrates the physical behavior underlying the two directional coefficients by comparing empirical cumulative distribution functions of nearest-neighbor pairs against all $44{,}850$ unordered event pairs in the primary sample. For each event, finding its geographic nearest neighbor and measuring the acute angle between their P axes yields a median angle of $34.4^\circ$, compared with $60.1^\circ$ across all event pairs (Figure~\ref{fig:cmt-physical}A). For reference, the median acute angle between two independent uniformly distributed axes in $\mathbb{RP}^2$ is $60^\circ$, close to the observed median across all event pairs. Conversely, finding each event's nearest neighbor in P-axis orientation and measuring the great-circle separation between their epicenters yields a median distance of $5{,}569$\,km, compared with $7{,}381$\,km across all pairs (Figure~\ref{fig:cmt-physical}B). These results reveal two complementary features of the association. Geographically nearby earthquakes tend to have more similar P axis orientations, while similar P axis orientations occur across widely separated geographic regions. The two panels express these directional relations in physically interpretable units of degrees and kilometers, respectively.

To examine the sensitivity of the observed association to spatiotemporal clustering, we apply joint catalog thinning with a $100$\,km and $30$-day window. Of the $4{,}484$ eligible events, $3{,}419$ are retained after thinning. We analyze three samples from the thinned catalog: the $231$ retained events from the primary sample, a new random sample of $300$ events, and an extended sample of $600$ events containing the latter. All three samples contain zero event pairs within both thresholds. Table~\ref{tab:cmt-sensitivity} shows that the association persists in both directions. In the extended sample, the bias corrected MSDC is $0.2847$ from location to P axis and $0.1243$ in the reverse direction. The median P axis angle at geographic nearest neighbors is $32.0^\circ$, compared with $60.0^\circ$ across all event pairs, closely matching the pattern observed in the primary sample.

We further examine the association by permuting P axis labels within the three focal depth groups ($<70$\,km, $70$ to $<300$\,km, and $\ge300$\,km), thereby preserving the orientation distribution of each group. In both the primary and extended samples, the observed MSDC from location to P axis exceeds all $9{,}999$ permutation values, yielding $p=0.0001$. The geographic association therefore remains evident when the orientation distributions within these depth groups are held fixed.

\begin{table}[tbp]
	\centering
	\caption{Sensitivity analysis under joint spatiotemporal thinning ($100$\,km and $30$-day window; zero within-window pairs in all three cohorts). All permutation MSDC $p$-values ($999$ replicates) equal $0.001$. The last column reports the nearest neighbor median (all-pairs median in parentheses) in degrees for Location $\to$ P axis and in kilometers for P axis $\to$ Location.}
	\label{tab:cmt-sensitivity}
	\small
	\setlength{\tabcolsep}{4.5pt}
	\resizebox{\linewidth}{!}{%
		\begin{tabular}{llccccc}
			\toprule
			Cohort ($n$) & Direction & $\widehat\xi_n^{\mathrm{bc}}$ & SE & Nominal 95\% CI & $p_{\mathrm{asymp}}$ & NN median (all) \\
			\midrule
			Retained ($231$) & Location $\to$ P axis & 0.2198 & 0.0451 & $[0.1314,0.3082]$ & $3.00\times10^{-18}$ & $38.9^\circ$ ($60.0^\circ$) \\
			& P axis $\to$ Location & 0.1994 & 0.0524 & $[0.0967,0.3020]$ & $1.57\times10^{-6}$ & $6{,}401$\,km ($7{,}952$\,km) \\
			\midrule
			Thinned ($300$) & Location $\to$ P axis & 0.1996 & 0.0363 & $[0.1285,0.2708]$ & $2.02\times10^{-19}$ & $41.2^\circ$ ($60.1^\circ$) \\
			& P axis $\to$ Location & 0.1115 & 0.0440 & $[0.0253,0.1978]$ & $1.45\times10^{-3}$ & $7{,}039$\,km ($8{,}172$\,km) \\
			\midrule
			Extended ($600$) & Location $\to$ P axis & 0.2847 & 0.0264 & $[0.2329,0.3365]$ & $1.46\times10^{-73}$ & $32.0^\circ$ ($60.0^\circ$) \\
			& P axis $\to$ Location & 0.1243 & 0.0315 & $[0.0626,0.1861]$ & $1.43\times10^{-6}$ & $6{,}734$\,km ($7{,}925$\,km) \\
			\bottomrule
		\end{tabular}%
	}
\end{table}

The reported confidence intervals for the two directional coefficients are nominal intervals under the i.i.d.\ reference theory of Section~\ref{sec:theory}, with catalog thinning controlling clustering within the specified window. The Global CMT analysis reveals a consistent association between geographic proximity and similarity in focal-mechanism P axis orientations. This pattern persists after spatiotemporal thinning and under depth stratified permutation calibration. In the reverse direction, similar P axis orientations occur over a broad range of geographic distances. The two directional MSDC estimates provide a quantitative characterization of these distinct features of earthquake source mechanisms.

\section{Discussion}\label{sec:discussion}

In this paper, we study directional dependence between random objects in general metric spaces through the Metric-Space Dependence Coefficient (MSDC). By integrating explained variation in conditional ball probabilities, MSDC provides a common scale for measuring distributional dependence without requiring a linear structure or a kernel on the response space. Its directional nature allows the same pair of random objects to be examined from two different perspectives. The Global CMT analysis illustrates the usefulness of this distinction. Geographic proximity is associated with similarity in focal-mechanism P axis orientations, while similar orientations occur across widely separated geographic regions.

A main contribution of this work is to develop statistical inference for directional dependence beyond testing independence. Under independence, the nearest neighbor estimator admits direct normal calibration without regression estimation or resampling. Under general alternatives, the proposed bias correction estimates local differences in the conditional MDF. The theoretical conditions are expressed in terms of local probability mass and regression accuracy in a Hilbert space, without requiring coordinate derivatives. Our simulation results show that bias correction improves the centering of the estimator, particularly as the predictor dimension increases. The feasible variance estimator further allows uncertainty in the estimated dependence strength to be quantified.

Several directions for further research arise from this framework. One is to develop methods for estimating conditional ball probabilities in general metric spaces. Joint inference for $\xi(X,Y)$ and $\xi(Y,X)$ is also of interest for comparing dependence strength across the two directions. Another natural extension is to study conditional dependence between random objects, which may be useful for variable importance and variable selection in metric spaces.


\bibliographystyle{apalike}
\bibliography{references}

\newpage

\end{document}